\documentclass[aps,prl,twocolumn,floatfix,superscriptaddress,amsmath,amssymb]{revtex4-2}
\usepackage{graphicx}
\usepackage{bm}
\usepackage{upgreek}
\usepackage{array}[=2016-10-06]

\newcommand{\kt}{\tilde k}
\newcommand{\Vt}{\tilde V}
\newcommand{\Ot}{\tilde\Omega}
\newcommand{\wt}{\tilde\omega}
\newcommand{\mR}{\langle R\rangle}
\newcommand{\Pp}{\Pi_{\mathrm p}}
\newcommand{\dd}{\mathrm d}

\begin{document}

\title{Pulsating sources pushed by their own waves}

\author{Elie Rapha\"el}
\email{elie.raphael@espci.fr}
\affiliation{UMR CNRS Gulliver 7083, ESPCI Paris, PSL Research University, 75005 Paris, France}
\author{Haim Diamant}
\email{hdiamant@tau.ac.il}
\affiliation{School of Chemistry and Center for Physics and Chemistry of Living Systems, Tel Aviv University, 69978 Tel Aviv, Israel}

\begin{abstract}
Ginzburg and Frank showed that an oscillator emits, at negative frequency in its frame, the waves it overtakes, and is excited at the expense of its translation. We identify the converse at a liquid surface: a pressure line of pulsating intensity, with no fore--aft asymmetry, can experience negative wave resistance, its pulsation feeding its translation. It is pushed by the wave it emits backward at positive frequency, once its width filters the shorter forward waves. A closed-form criterion predicts thrust for widths of order a tenth of a wavelength even when the source overtakes no wave.
\end{abstract}

\maketitle

% =====================================================================
% 1. Introduction
% =====================================================================

A disturbance that moves along a fluid surface radiates surface waves and, in doing so, experiences a resistive force, the wave resistance~\cite{Havelock1918,RaphaelDeGennes1996}. If the disturbance also oscillates, each wave has a Doppler-shifted frequency in the frame of the disturbance, and the sign of this frequency decides whether the oscillation is damped or excited. The waves whose crests the disturbance overtakes have a negative frequency in its frame: in this anomalous Doppler effect, identified by Ginzburg and Frank, the oscillation is excited at the expense of the translation~\cite{GinzburgFrank1947,Ginzburg1996}. Anomalous emission underlies radiative friction and instabilities of moving oscillators in hydrodynamics~\cite{GaponovGrekhov1983,Ostrovskii1986,Abramovich1986} and in mechanics~\cite{Metrikine1994}. In the converse process, known as wave propulsion, the oscillation drives the translation.

Oscillating floating bodies propel themselves by radiating more waves backward than forward~\cite{HarrisBarotta2025}. The asymmetry comes from the shape of the body or from the combination of heave and pitch~\cite{LonguetHiggins1977,Rhee2022,Ho2023,Benham2022,Benham2024}. Heave alone, applied to a symmetric profile, was expected to feel only a small mean force~\cite{Benham2022}, which vanishes without drift~\cite{Benham2024}. In shallow water, O'Donovan \textit{et al.} computed the thrust on a translating pressure source of finite length from its Doppler-shifted fore and aft waves, and optimized the complex amplitude of its oscillation along the source to suppress the forward wave~\cite{ODonovan2026}. Since the Doppler shift alone separates the fore and aft wavenumbers, such thrust needs no dispersion. Along elastic guides, wave propulsors combine phase-shifted sources so that together they radiate on one side only~\cite{Boldin1991,Lisenkova2007}. In these devices, the forward wave is weakened by an asymmetry built into the source. A source without such an asymmetry can nevertheless feel a negative mean resistance. L.~J. Doctors found the part of the resistance of a heaving air cushion that is due to its pulsation negative at some speeds and frequencies~\cite{Doctors1978}, as did Haussling and Van Eseltine~\cite{HausslingVanEseltine1978}, and a symmetric obstacle of oscillating strength in a supersonic Bose--Einstein condensate was found numerically to feel a negative mean drag~\cite{KhamisGammal2013}. These case-by-case computations did not identify the wave responsible, nor give a criterion for the sign of the force. Translating oscillating sources also make up the wake of a slaloming swimmer~\cite{RoccuzzoHerault2026}, and walking droplets ride waves sustained by a vibrated bath~\cite{Couder2005,Bush2015}.

Here the source is a line of pressure, uniform along one direction of the surface, that translates perpendicular to itself at constant speed on deep water while only its intensity pulsates. It needs no fore--aft asymmetry: even a symmetric pressure profile can be pushed. A line of zero width is dragged at every nonzero speed and frequency~\cite{DiamantRaphael2026}, but we show that a source of finite width can have a negative wave resistance and be pushed. The wave that pushes it is the retrograde wave, emitted backward at a positive frequency in the frame of the source, whereas the waves emitted through the anomalous Doppler effect only drag. The retrograde wave exists at every speed, even below the minimum phase speed $c_{\min}$, where the source overtakes no wave and a steady source radiates nothing~\cite{RaphaelDeGennes1996}. In terms of energy, the process is the converse of the Ginzburg--Frank effect: the pulsation feeds the translation. The Doppler shift makes the forward waves shorter than the retrograde one, and a source of finite width radiates short waves more weakly than long ones. At small speed and high frequency, a pressure profile whose power spectrum decays faster than $1/k$, with $k$ the wavenumber, weakens the forward waves enough to reverse the sign of the force, by a criterion that does not involve the speed. We obtain the force in closed form and identify the wave that causes the thrust. The force can be negative even below $c_{\min}$, a regime absent for pure gravity waves, as in Refs.~\cite{Doctors1978,HausslingVanEseltine1978}, and not reached by the supersonic study of Ref.~\cite{KhamisGammal2013}. Simulations started from rest confirm the mean force.

% =====================================================================
% 2. Model and two no-go statements
% =====================================================================

We consider a pressure source $P$ acting on the free surface of a deep, inviscid liquid of density $\rho$ and surface tension $\gamma$, under gravity $g$. The source is uniform along $y$ and translates at constant speed $V$ toward $-x$, the forward direction. Its intensity pulsates at frequency $\Omega$:
\begin{equation}
  P(x,t)=p_e(x+Vt)\cos(\Omega t) .
  \label{eq:model}
\end{equation}
The profile $p_e$ is fixed and real, and need not be symmetric; only its amplitude is modulated. Since the pressure force is normal to the tilted surface $z=\zeta(x,t)$, the liquid exerts on the source a force with a horizontal component, the wave resistance of Havelock~\cite{Havelock1918}. Per unit length, it reads
\begin{equation}
  R(t)=-\int P\,\partial_x\zeta\,\dd x ,
  \label{eq:R}
\end{equation}
counted positive when it opposes the motion. The slope $\partial_x\zeta$ is itself created by $P$, which makes $R$ quadratic in the forcing, and we compute it within linear theory. Wavenumbers are scaled by the capillary wavenumber $k_c=(\rho g/\gamma)^{1/2}$, speeds by the minimum phase speed $c_{\min}=(4g\gamma/\rho)^{1/4}$, and frequencies by $\omega_c=c_{\min}k_c$, scaled quantities carrying a tilde. For water ($\gamma=72$~mN/m), $k_c^{-1}=2.71$~mm, $c_{\min}=23.1$~cm/s and $\omega_c=85.1$~s$^{-1}$.

The surface waves have the dispersion relation $\omega(k)=(gk+\gamma k^3/\rho)^{1/2}$~\cite{Lighthill1978} and the phase speed $c(k)=\omega/k$. Pulsation splits the forcing into the sidebands $kV\pm\Omega$. A mode of wavenumber $k$ radiates when $\omega(k)$ equals $|kV\pm\Omega|$, as is classical in ship hydrodynamics~\cite{Haskind1946,WehausenLaitone1960}. For a line of zero width, $p_e=p\,\delta(x)$, we obtained the mean resistance over a cycle as a sum over the radiated modes, and showed that it is always positive~\cite{DiamantRaphael2026}. A profile of finite width and total force $p=\int p_e\,\dd x\neq0$ reweights each mode by its form factor, the normalized power spectrum $\mathcal F(k)=|\hat p_e(k)|^2/p^2$ (End Matter):
\begin{equation}
  \begin{gathered}
  \mR=\frac{p^2}{4\gamma}\sum_n\sigma_n\,\mathcal F(k_n)\,\frac{\kt_n^2}{|P_j'(\kt_n)|},\\
  P_{1,2}(\kt)=2\big[\wt^{\,2}-(\kt\Vt\pm\Ot)^2\big],\quad \wt^{\,2}=(\kt+\kt^3)/2.
  \end{gathered}
  \label{eq:Rw}
\end{equation}
Off the resonance lines, on which two roots merge, the sum runs over the positive roots $\kt_n$ of $P_1$ and $P_2$. Here $P_j'$ is the derivative, with respect to $\kt$, of the polynomial of which $\kt_n$ is a root, and we call $\kt_n^2/|P_j'|$ the kinematic weight of wave $n$. The sign $\sigma_n=\mathrm{sgn}(k_nV\pm\Omega)$ of the corresponding sideband frequency gives the direction in which the crests travel in the laboratory, forward for $\sigma_n=+1$ and backward for $\sigma_n=-1$~\cite{DiamantRaphael2026}. The pressure profile enters only through $\mathcal F$, which is even in $k$ for any real profile and equals $1$ at $k=0$. Hence $p_e(x)$ and its mirror image $p_e(-x)$, which have the same $\mathcal F$, feel the same mean force. This symmetry holds for any separable forcing; a phase that varies along the source, as in heave and pitch out of phase~\cite{Benham2022} or in Ref.~\cite{ODonovan2026}, breaks it. As the width of a profile tends to zero at fixed total force $p$, $\mathcal F\to1$ and the profile acts as the line of zero width.

The only negative term in Eq.~\eqref{eq:Rw} comes from the retrograde wave $k_*$. It is the single root of $P_2$ with $k_*V<\Omega$, and it exists at every $V>0$ once $\Omega\neq0$~\cite{DiamantRaphael2026}. Two cases are settled whatever the pressure profile. A source that does not pulsate ($\Omega=0$) radiates only crests that travel forward, and $\mR\ge0$. A source that pulsates without advancing ($V=0$) emits the same wave on both sides. The integrand of $R(t)$ in Fourier space is then odd in $k$, so $R(t)=0$ at every instant, whether or not the profile is symmetric: the waves radiated toward $+x$ and $-x$ have equal amplitudes and carry away opposite momenta. Thrust thus requires both motion and pulsation. Yet even with both, a line of zero width is always dragged, because the smallest root $k_u$ of $P_1$ alone outweighs the retrograde term~\cite{DiamantRaphael2026}.

\begin{figure}[t]
  \includegraphics[width=\columnwidth]{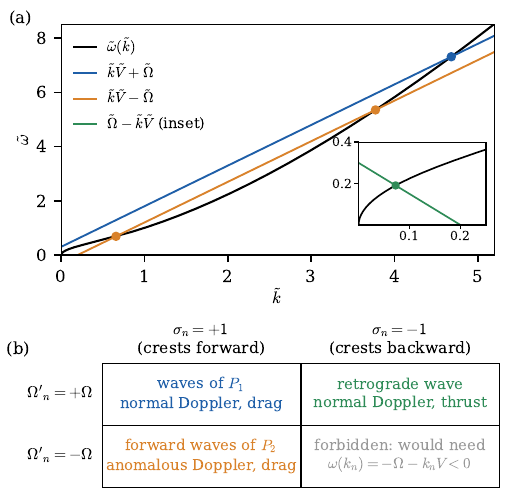}
  \caption{Classification of the radiated waves. (a) Graphical construction at $\Vt=1.5$, $\Ot=0.3$: the radiated waves (disks) are the intersections of the dispersion curve $\wt(\kt)$ (black) with the lines $\kt\Vt+\Ot$ (root of $P_1$), $\kt\Vt-\Ot$ (two forward roots of $P_2$) and $\Ot-\kt\Vt$ (retrograde root of $P_2$, shown in the inset only). (b) Classification by the direction of the crests in the laboratory, $\sigma_n$, and by the frequency in the frame of the source, $\Omega'_n$.}
  \label{fig:channels}
\end{figure}

% =====================================================================
% 3. Doppler channels
% =====================================================================

The sign of each term is best read from the power supplied to the liquid by the external agent that moves and modulates the source, $\Pi=-\int P\,\partial_t\zeta|_x\,\dd x$. In the frame of the source, $x'=x+Vt$, one has $\partial_t\zeta|_x=\partial_t\zeta|_{x'}+V\partial_{x'}\zeta$, and $\Pi=VR+\Pp$ splits into a translation part and a pulsation part, $\Pp=-\int P\,\partial_t\zeta|_{x'}\,\dd x'$. Let $\Phi_n\ge0$ be the mean power carried away by wave $n$: its wave train lengthens steadily, and $\Phi_n$ is the rate at which the energy of the train grows. The energy of the liquid then grows as $\Phi_{\rm tot}t$, with $\Phi_{\rm tot}=\sum_n\Phi_n$, plus a part periodic in time. Since the liquid is assumed inviscid, nothing is dissipated, and the mean power supplied equals $\Phi_{\rm tot}$, which is positive:
\begin{equation}
  V\mR+\langle\Pp\rangle=\Phi_{\rm tot} .
  \label{eq:balance}
\end{equation}
Energetically, the source is pushed, $\mR<0$, exactly when the pulsation supplies more power than the waves carry away, $\langle\Pp\rangle>\Phi_{\rm tot}$, the excess being the work done on the translation. The same split underlies the negative resistance due to pulsation found for heaving air cushions in two and three dimensions~\cite{Doctors1978,HausslingVanEseltine1978}. For a line of zero width, $\langle\Pp\rangle<\Phi_{\rm tot}$ at every speed and frequency~\cite{DiamantRaphael2026}. What follows shows where, in the $(\Vt,\Ot)$ plane, a finite width reverses this inequality, whose terms split wave by wave. With $\mathcal N_n=\Phi_n/\omega(k_n)$ the wave-action flux of wave $n$, the wave's contributions to $\mR$ and to $\langle\Pp\rangle$ are (End Matter)
\begin{equation}
  r_n=\sigma_nk_n\mathcal N_n,\quad
  \pi_n=\Omega'_n\mathcal N_n,\quad
  \Omega'_n\equiv\omega(k_n)-\sigma_nk_nV .
  \label{eq:modes}
\end{equation}
Here $\Omega'_n$ is the frequency of the wave in the frame of the source. It equals $+\Omega$ for the roots of $P_1$ and for $k_*$, and $-\Omega$ for the forward roots of $P_2$. The energy part of this split is the classical rule of Doppler emission~\cite{GinzburgFrank1947,Ginzburg1996,Metrikine1994}. Each unit of wave action emitted carries the energy $\Omega'_n$ in the frame of the source and the momentum $\sigma_nk_n$, the component of its wavevector along the direction of motion. Summed over the waves, the contributions $r_n$ give $\mR=\sum_n\sigma_nk_n\mathcal N_n$, which expresses Eq.~\eqref{eq:Rw} through the momentum carried away by the waves far from the source~\cite{DiamantRaphael2026,GruePalm1985}.

The signs $\sigma_n$ and $\Omega'_n/\Omega$ sort the waves into three channels (Fig.~\ref{fig:channels}). The fourth combination is forbidden, since it would require $\omega(k_n)=-\Omega-k_nV<0$. The waves of $P_1$ have crests faster than the source ($c(k_n)>V$, $\sigma_n=+1$, $\Omega'_n=+\Omega$). In this normal Doppler effect, translation and pulsation both supply energy, and the source is dragged. The forward waves of $P_2$ have crests slower than the source, $c(k_n)<V$, and in the frame of the source they move backward ($\Omega'_n=-\Omega$). In this anomalous Doppler effect (in the sense of Ginzburg and Frank~\cite{GinzburgFrank1947,Ginzburg1996}), translation supplies $Vr_n=\Phi_n+\Omega\mathcal N_n$, more than the wave carries; the pulsation receives the excess, $\pi_n=-\Omega\mathcal N_n<0$, and the source is again dragged. Since $c\ge c_{\min}$, this channel requires $V>c_{\min}$. The retrograde wave is also emitted by the normal Doppler effect ($\Omega'_*=+\Omega$), but backward ($\sigma_*=-1$). The pulsation supplies $\Omega\mathcal N_*$, while the wave carries away only $(\Omega-k_*V)\mathcal N_*$. The difference is the work done per unit time by a forward force $k_*\mathcal N_*$. The retrograde wave thus acts as the jet of a propeller, an analogy drawn by Vesnitskii, Romanov and Utkin~\cite{Vesnitskii1989}; the efficiency of this propeller is bounded in the End Matter.

% =====================================================================
% 4. When a finite source is pushed
% =====================================================================

The pressure profile enters these balances only through $\mathcal N_n\propto \mathcal F(k_n)$, and the retrograde wave is the longest of all radiated waves, since every forward wave has $k_n>k_*$ (End Matter). A profile that filters short waves therefore weakens the channels of drag more than the channel of thrust. Off the resonance lines, the kinematic weight of $k_u$ exceeds that of $k_*$~\cite{DiamantRaphael2026}, which proves positivity of $\mR$ for the line of zero width; hence, all other terms being positive, $\mR>0$ whenever $\mathcal F(k_u)\ge \mathcal F(k_*)$ and $\mathcal F(k_u)>0$. For a strictly decreasing spectrum, this sufficient condition for drag never applies. Conversely, at any point $(\Vt,\Ot)$ off the resonance lines, a wide enough source whose spectrum decays faster than any power of $k$ without vanishing, a Gaussian for instance, is pushed, since $k_*$ is the smallest radiated wavenumber (Supplemental Material~\cite{SM}).

\begin{figure}[t]
  \includegraphics[width=\columnwidth]{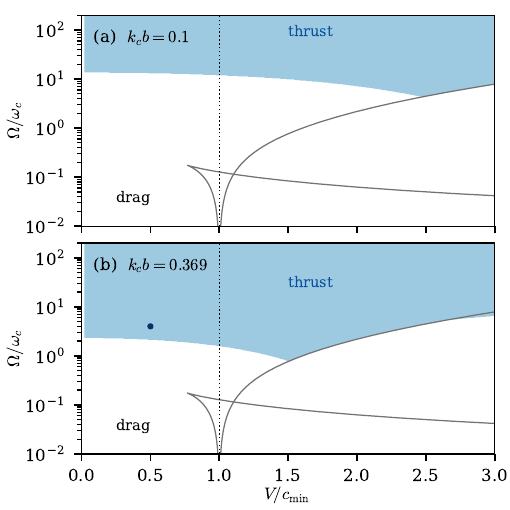}
  \caption{Sign of the mean force on Gaussian sources of width $k_cb=0.1$ (a) and $0.369$ (b), the latter corresponding to $b=1$~mm on water, computed from the exact roots of $P_1$ and $P_2$; $\Omega/\omega_c=\Ot$. Shaded: thrust, $\mR<0$. Dotted: $V=c_{\min}$. Gray: resonance lines, where a radiated wave has group velocity $V$ and stays with the source~\cite{DiamantRaphael2026}; the rising branch is that of $P_2$, the others bound the region where $P_1$ has three positive roots. Dot: $V=0.5\,c_{\min}$, $\Ot=4$ ($54$~Hz), where $\mR=-0.017\,p^2/\gamma$.}
  \label{fig:map}
\end{figure}

For a given pressure profile, the sign of the mean force is set by how fast $\mathcal F$ decays at the radiated wavenumbers. In the two-wave regime, in which only $k_u$ and $k_*$ radiate, as at every speed below $0.77\,c_{\min}$, the minimum of the group velocity $c_g=\dd\omega/\dd k$~\cite{Kolomeisky2023}, the sum reduces to two terms. If, moreover, $V\ll c_g$, which holds at small speed and at low and high frequency, the sign follows in closed form: both waves are close to the wavenumber $k_0$ emitted by a source pulsating in place, $\omega(k_0)=\Omega$, and the Doppler shift places them at $k_{u,*}\simeq k_0(1\pm V/c_g)$, with $c_g$ taken at $k_0$. The forward wave weighs more by $2V/c_g$, since its train lengthens relative to the source at the rate $c_g-V$ instead of $c_g+V$, but it lies higher in $k$ by $2k_0V/c_g$, where the profile filters it more. To first order in $V/c_g$ (End Matter),
\begin{equation}
  \mR\simeq\frac{p^2V}{4\rho\,c_g}\,\frac{\dd}{\dd k}\!\left[\frac{k^3\mathcal F}{\omega\,c_g}\right]_{k_0}.
  \label{eq:tail}
\end{equation}
The neglected terms are second order in $V/c_g$, provided that $\mathcal F$ changes little between $k_*$ and $k_u$, $(V/c_g)|\dd\ln \mathcal F/\dd\ln k|\ll1$. The source is therefore pushed, independently of $V$ at this order, if and only if
\begin{equation}
  -\frac{\dd\ln \mathcal F}{\dd\ln k}\bigg|_{k_0}>\alpha(k_0),\qquad \alpha(k)\equiv\frac{\dd\ln[k^3/(\omega c_g)]}{\dd\ln k}.
  \label{eq:criterion}
\end{equation}
At high frequency, where the waves are capillary ripples, $\alpha=1$, and the spectrum must decay faster than $1/k$ for thrust. In this limit, for $\lambda=2\Vt^3/\Ot<27/4$ and at any speed without assuming $V\ll c_g$ (End Matter),
\begin{equation}
  \frac{\mR}{p^2/\gamma}=\frac14\left[\frac{1+u_u}{3+u_u}\,\mathcal F(k_u)-\frac{1-u_*}{3-u_*}\,\mathcal F(k_*)\right],
  \label{eq:EMtwo}
\end{equation}
where $u_u=k_uV/\Omega$ and $u_*=k_*V/\Omega<1$ are the roots of $u^3=\lambda(u+1)^2$ and $u^3=\lambda(u-1)^2$. For $\mathcal F=1$ (line of zero width) and small $\lambda$, this is the $\Ot^{-1/3}$ tail of $\mR$ found in Ref.~\cite{DiamantRaphael2026}; a finite width cuts it off at short wavelengths and can reverse it. At low frequency, where the waves are gravity waves, $\alpha=3$. As $\Omega\to0$ at fixed width, $\mathcal F(k_0)\to1$ and the profile acts as a line of zero width: Eq.~\eqref{eq:tail} gives the drag $\mR\simeq24\,\Vt\,\Ot^5\,p^2/\gamma$ found in Ref.~\cite{DiamantRaphael2026}.

For a Gaussian profile of rms width $b$, $p_e\propto e^{-x^2/2b^2}$ and $\mathcal F=e^{-k^2b^2}$. Criterion~\eqref{eq:criterion} then reads $2(k_0b)^2>\alpha(k_0)=3(1+\kt_0^2)/(1+3\kt_0^2)$. For narrow sources, $k_cb\ll1$, the threshold of thrust is at $\Ot=\Ot_c\big[1+2(k_cb)^2\big]$, where $\Ot_c=2^{-5/4}(k_cb)^{-3/2}$ is its value for purely capillary waves. At high frequency the source is pushed once $b$ exceeds $0.11$ times the emitted wavelength $2\pi/k_0$. For wide sources, $k_cb\gg1$, the threshold approaches $\Ot_f=(3/8)^{1/4}(k_cb)^{-1/2}$, where $b$ is $0.19$ times the emitted wavelength.

\begin{figure}[t]
  \includegraphics[width=\columnwidth]{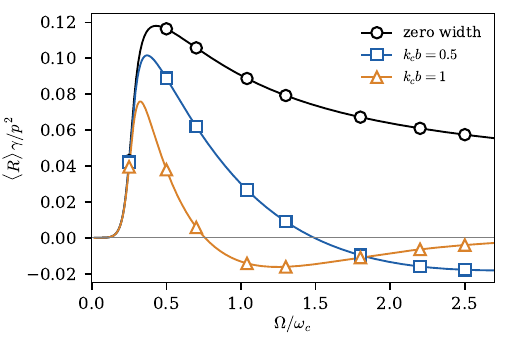}
  \caption{Mean force at $\Vt=0.5$ for the line of zero width and for Gaussian sources of width $k_cb=0.5$ and $1$. Lines: sum over the exact roots of $P_1$ and $P_2$ (Eq.~\eqref{eq:Rw}). Symbols: $R(t)$ averaged over periods $25$--$36$ of simulations started from rest. The mean force changes sign at $\Ot=1.49$ for $k_cb=0.5$ and at $\Ot=0.76$ for $k_cb=1$.}
  \label{fig:check}
\end{figure}

Figure~\ref{fig:map} shows the sign of $\mR$ over the $(\Vt,\Ot)$ plane for two Gaussian sources. Along the line $\Vt=0.5$, Fig.~\ref{fig:check} shows the mean force changing sign as $\Omega$ increases. At small $\Vt$, the boundary of the thrust region is horizontal (Fig.~\ref{fig:map}), at the threshold given by Eq.~\eqref{eq:criterion}: $\Ot=13.56$ for $k_cb=0.1$ and $2.31$ for $k_cb=0.369$, that is, $2\%$ and $23\%$ above $\Ot_c$. At larger speeds the boundary dips toward the resonance line of $P_2$ (Fig.~\ref{fig:map}), where two forward roots of $P_2$ merge. Near this line, $k_u>10\,k_*$, and $k_u$ is filtered more easily. The lowest thrust frequency lies about three times below $\Ot_c$ for a narrow source, at the bottom of this dip, and about three times below $\Ot_f$ for a wide source ($k_cb\gtrsim10$), well above $c_{\min}$. Both lie at the edge of a resonance, where viscosity, absent here, may shift them (Supplemental Material); the threshold of Eq.~\eqref{eq:criterion} lies far from any resonance.

% =====================================================================
% 5. Independent check
% =====================================================================

Equations~\eqref{eq:Rw}--\eqref{eq:modes} rest on the time-periodic steady state and on the radiation condition, which retains only waves that move away from the source. Solving the initial-value problem bypasses both. Each Fourier mode of the surface obeys $\partial_{tt}\hat\zeta+\omega^2(k)\,\hat\zeta=-(|k|/\rho)\hat P(k,t)$, without damping. From a surface at rest, we switch the pulsation on gradually over the first four periods and average $R(t)$ over periods $25$ to $36$. Starting from rest imposes the radiation condition physically: every wave present has been emitted by the source. For steady sources, it is classical that this gives the same result as an infinitesimal damping~\cite{Lighthill1978}, the device used in Ref.~\cite{DiamantRaphael2026}; the End Matter shows that this holds for each radiated wave, the retrograde one included. Figure~\ref{fig:check} compares the result with Eq.~\eqref{eq:Rw} at $\Vt=0.5$, for the line of zero width and for two Gaussian sources whose sign change falls within the range shown. The simulated values agree with the sum over the exact roots to within the accuracy of the time integration, on both sides of the sign change (Supplemental Material).

% =====================================================================
% 6. Orders of magnitude and realizations
% =====================================================================

To fix orders of magnitude, consider on water a Gaussian source of width $b=1$~mm ($k_cb=0.369$) moving at $V=0.5\,c_{\min}=11.5$~cm/s. At this speed the source is pushed above $29$~Hz ($\Ot=2.12$). As $V\to0$ the threshold rises to $31$~Hz, the value given by criterion~\eqref{eq:criterion}. At $54$~Hz ($\Ot=4$, the dot in Fig.~\ref{fig:map}(b)), near the maximum of the thrust at this speed (Supplemental Material), $\mR=-0.017\,p^2/\gamma$. The two radiated waves are a forward wave of wavelength $4.1$~mm, which runs ahead of the source, and the retrograde wave, of wavelength $7.2$~mm, which trails behind it. Surface slopes scale as $p/\gamma$ and the force as $p^2/\gamma$. For $p/\gamma=0.3$, the slope of the surface stays below $0.05$ and its elevation below $60$~$\upmu$m. The peak pressure is then $8.6$~Pa, and the thrust is $0.11$~mN/m, about $5.5$~$\upmu$N on a line $5$~cm long. If each mode is damped at the rate $2\nu k^2$ ($\nu$ the kinematic viscosity of water), a rate that at the threshold, $29$~Hz, stays below $1.2\%$ of $\Omega$, the threshold at this speed moves by less than $1\%$ (Supplemental Material).

As proposed in Ref.~\cite{DiamantRaphael2026}, the radiation pressure of an acoustic beam of modulated intensity, focused on a moving line, would impose such a pressure without contact, provided its intensity is insensitive to the small deformation of the surface (Supplemental Material). Since radiation pressure cannot be negative, the beam carries, besides the oscillating pressure, a steady pressure, which leaves $\mR$ unchanged below $c_{\min}$ but deforms the surface (slope up to $0.09$ at $p/\gamma=0.3$; Supplemental Material). The force then acts on the beam rather than on a body, so that $\mR$ must be inferred from the amplitudes of the surface waves on both sides of the source, through Eq.~\eqref{eq:modes} (Supplemental Material).

% =====================================================================
% 7. Outlook
% =====================================================================

At the liquid surface, thrust requires a profile whose spectrum weakens the shorter forward waves more than the longer retrograde one. Dispersion sets a speed $c_{\min}$ below which a steady source feels no drag at all, while the pulsating source can still be pushed. By Eq.~\eqref{eq:tail}, the slope $\dd\mR/\dd V$ at $V=0$, computed for prescribed motion, is negative when criterion~\eqref{eq:criterion} holds. A free body carrying such a source could then leave rest spontaneously, as walking droplets do~\cite{Couder2005,Bush2015}; we leave the analysis of this instability to future work. How viscosity, absent from this linear analysis, shifts the boundary of thrust near the resonance lines, and what limits the thrust at large amplitude, remain open.

\begin{acknowledgments}
We thank Emmanuel Fort for stimulating discussions and Eugene Kolomeisky for helpful correspondence. H.D. is grateful to the Gulliver laboratory, ESPCI Paris, for its hospitality, and acknowledges support from the Israel Science Foundation (Grant No.~1611/24).
\end{acknowledgments}

% =====================================================================
% References
% =====================================================================

% =====================================================================
% End Matter (placed after the references, as PRL prints it)
% =====================================================================

\section*{End Matter}

\paragraph*{Mean force for an arbitrary profile.} We derive Eq.~\eqref{eq:Rw} for an arbitrary profile, which generalizes the result of Ref.~\cite{DiamantRaphael2026} for a line of zero width. With $\hat f(k)=\int f(x)\,e^{-ikx}\dd x$, each Fourier mode of the surface obeys
\begin{equation}
  \partial_{tt}\hat\zeta+2\varepsilon\,\partial_t\hat\zeta+\omega^2\hat\zeta=-\frac{|k|}{\rho}\,\hat p_e(k)\,e^{ikVt}\cos(\Omega t) ,
  \label{eq:EMosc}
\end{equation}
where the damping $\varepsilon\to0^+$ imposes the radiation condition~\cite{DiamantRaphael2026}. With $\cos(\Omega t)$ written as two exponentials, the periodic solution is $\hat\zeta=\hat p_e(k)\,G(k,t)$, with $G(k,t)=(|k|/2\rho)\sum_j e^{i\omega_{fj}t}/(D_j-2i\varepsilon\omega_{fj})$, where $\omega_{fj}=kV+s_j\Omega$, with $s_{1,2}=\pm1$, are the sideband frequencies and $D_j=\omega_{fj}^2-\omega^2$. By Parseval, $R(t)=-\int(\dd k/2\pi)\,\hat P^*\,ik\,\hat\zeta$ involves the profile only through $|\hat p_e|^2$. Since $p_e$ is real, $\hat p_e(-k)=\hat p_e^*(k)$ and $G(-k,t)=G^*(k,t)$, and the integral can be folded onto $k>0$ whether or not $p_e$ is even. Over a period, the cross terms between sidebands average out. The two sidebands exchange under $k\to-k$, so that the sum $\sum_jD_j/(D_j^2+4\varepsilon^2\omega_{fj}^2)$ is even in $k$ and vanishes once multiplied by $ik$:
\begin{equation}
  \mR=\frac1\rho\int_0^\infty\frac{\dd k}{2\pi}\,k^2|\hat p_e|^2\sum_j\frac{\varepsilon\,\omega_{fj}}{D_j^2+4\varepsilon^2\omega_{fj}^2}.
  \label{eq:EMint}
\end{equation}
As $\varepsilon\to0^+$, each fraction tends to $(\pi/2)\,\mathrm{sgn}(\omega_{fj})\,\delta(D_j)$, and the root $k_n$ of $D_j$ contributes
\begin{equation}
  r_n=\sigma_n\,\frac{k_n^2\,|\hat p_e(k_n)|^2}{4\rho\,|D_j'(k_n)|},\qquad\sigma_n=\mathrm{sgn}(\omega_{f,n}),
  \label{eq:EMrn}
\end{equation}
where $\omega_{f,n}$ is the sideband frequency at $k_n$; this is Eq.~\eqref{eq:Rw}, with $D_j=-\tfrac12\omega_c^2P_j$. The limit changes sign with $\varepsilon$: the advanced condition, $\varepsilon\to0^-$, reverses every term. At a root $\omega_{f,n}=\sigma_n\omega$, which gives $|D_j'|=2\omega|c_{g,n}-\sigma_nV|$, with $c_g=\dd\omega/\dd k$~\cite{DiamantRaphael2026}.

\paragraph*{Start from rest.} We show that switching the pulsation on from rest selects, for every radiated wave, the radiation condition imposed above by $\varepsilon\to0^+$. At $\varepsilon=0$ the periodic solution is not unique: free waves of frequency $\pm\Omega$ in the frame of the source, which are the radiated roots, can be added to it. For a pressure applied at $t=0$ to a surface at rest, each mode is the periodic solution plus free waves emitted at the start,
\begin{equation}
  \frac{\hat\zeta}{\hat p_e}=G_0(k,t)-\frac{|k|}{4\rho}\sum_j\frac{1}{D_j}\sum_\pm\Big(1\pm\frac{\omega_{fj}}{\omega}\Big)e^{\pm i\omega t},
  \label{eq:EMrest}
\end{equation}
with $G_0(k,t)$ the periodic response $G(k,t)$ defined after Eq.~\eqref{eq:EMosc}, taken at $\varepsilon=0$. Near a root, the periodic term and one free term are each singular, but their sum is finite. Set $\Delta=\omega-\omega_{fj}$ near a forward root, where $\omega_{fj}\to\omega$, and $\Delta=-(\omega+\omega_{fj})$ near the retrograde one, where $\omega_{fj}\to-\omega$. In the frame of the source, the singular part is then proportional to $e^{is_j\Omega t}(1-e^{i\Delta t})/D_j$, with $D_j\simeq\mp2\omega\Delta$. As $t\to\infty$, $(1-e^{i\Delta t})/\Delta$ tends to $\mathrm P(1/\Delta)-i\pi\,\delta(\Delta)$, where $\mathrm P$ is the principal value. This is the limit $\varepsilon\to0^+$ of $1/(\Delta+i\varepsilon)$, and $D_j-2i\varepsilon\omega_{fj}\simeq\mp2\omega(\Delta+i\varepsilon)$. Away from the roots, the free waves decay near the source (Supplemental Material). Starting from rest thus selects the radiation condition for every root, the retrograde one included. A gradual switch-on, as in the simulations, changes only the free waves emitted during the ramp; since the response remains causal, the limit is the same.

\paragraph*{Wave-by-wave balance.} We derive Eq.~\eqref{eq:modes}, which splits the mean force and the pulsation power among the radiated waves. In the frame of the source, the sideband $j$ of a mode $k>0$ varies as $e^{is_j\Omega t}$. The pulsation power involves $\partial_t\zeta|_{x'}$, which multiplies each mode by $is_j\Omega$ where $R$ involves $ik$; the rest of the calculation is identical, and wave $n$ contributes $\pi_n=s_j(\Omega/k_n)\,r_n$ to $\langle\Pp\rangle$. The power it receives from the external agent is therefore $Vr_n+\pi_n=r_n\,\omega_{f,n}/k_n=\omega(k_n)|r_n|/k_n\ge0$. Far from the source, the pole at $k_n$ gives a wave train of amplitude $|\zeta_n|=k_n|\hat p_e(k_n)|/(\rho|D_j'|)$, whose mean energy per unit area is $\bar E_n=\rho\,\omega^2|\zeta_n|^2/(2k_n)$. The train lengthens at the rate $|c_{g,n}-\sigma_nV|$, so that
\begin{equation}
  \Phi_n=\bar E_n\,|c_{g,n}-\sigma_nV|=\omega(k_n)\,\frac{|r_n|}{k_n}=Vr_n+\pi_n .
  \label{eq:EMphi}
\end{equation}
Hence $\mathcal N_n=|r_n|/k_n$, $r_n=\sigma_nk_n\mathcal N_n$ and $\pi_n=s_j\sigma_n\Omega\,\mathcal N_n=\Omega'_n\mathcal N_n$, which is Eq.~\eqref{eq:modes}; summing gives $\mR=\sum_n\sigma_nk_n\mathcal N_n$ and Eq.~\eqref{eq:balance}.

\paragraph*{Ordering, sufficient condition and efficiency.} We show that the retrograde wave is the longest radiated wave, and derive from this ordering the sufficient condition for drag, $\mathcal F(k_u)\ge\mathcal F(k_*)$, quoted in the text and a bound on the efficiency. Since $\wt$ increases with $\kt$, the roots of $P_1$ satisfy $\wt(\kt_n)=\Ot+\kt_n\Vt>\Ot-\kt_*\Vt=\wt(\kt_*)$, and the forward roots of $P_2$ satisfy $\kt_n\Vt>\Ot>\kt_*\Vt$: every forward wave has $k_n>k_*$. All terms but the retrograde one are positive, so that $\mR\ge(p^2/4\gamma)[A_u\mathcal F(k_u)-A_*\mathcal F(k_*)]$, with $A_n=\kt_n^2/|P_j'(\kt_n)|$; since $A_u>A_*$~\cite{DiamantRaphael2026}, $\mR>0$ whenever $\mathcal F(k_u)\ge \mathcal F(k_*)$ and $\mathcal F(k_u)>0$. The Froude efficiency of a propeller that radiates a single wave behind it, $V/(V+c_*)$ with $c_*$ the phase speed of that wave, was obtained by Coene for a two-dimensional body~\cite{Coene1985} and by Vesnitskii \textit{et al.} for an object on an elastic guide~\cite{Vesnitskii1989}. It bounds the efficiency $\mathcal E=V|\mR|/\langle\Pp\rangle$ for any number of waves. When $\mR<0$, Eq.~\eqref{eq:balance} gives $\langle\Pp\rangle=V|\mR|+\Phi_{\rm tot}$, hence $\mathcal E=V|\mR|/(V|\mR|+\Phi_{\rm tot})$. Forward waves add to both $\mR$ and $\Phi_{\rm tot}$, so that $V|\mR|\le k_*V\mathcal N_*$ and $\Phi_{\rm tot}\ge(\Omega-k_*V)\mathcal N_*$, whence $\mathcal E\le k_*V/\Omega=V/(V+c_*)$, using $\Omega=k_*V+\omega(k_*)$. Since $\omega$ grows faster than $kV$ at large $k$, $P_1$ always has a root; the bound is therefore reached only if $\mathcal F$ vanishes at every forward root.

\paragraph*{Two-wave regime.} We derive Eqs.~\eqref{eq:tail} and~\eqref{eq:criterion}, give their capillary and gravity limits, solve the capillary model at any speed, and estimate the next order. In the two-wave regime, only $k_u$ and $k_*$ radiate: this holds at every $V$ below the minimum group velocity, $0.77\,c_{\min}$, where $P_1$ has a single root and $P_2$ no forward root, and at any speed for $\Omega$ above all the resonance lines of Fig.~\ref{fig:map}. When, in addition, $V\ll c_g$, these waves lie at $k_{u,*}\simeq k_0(1\pm V/c_g)$. With $|D_j'|=2\omega|c_{g,n}-\sigma_nV|$, each term of Eq.~\eqref{eq:EMrn} is $\sigma_nH(k_n)/(1-\sigma_nV/c_g)$, with $H=k^2|\hat p_e|^2/(8\rho\,\omega c_g)$; taking $c_g$ in the denominator at $k_0$ rather than at $k_n$ changes only the second order. Expanding to first order in $V/c_g$ gives $\mR\simeq(2V/c_g)\,\dd(kH)/\dd k$ at $k_0$, which is Eq.~\eqref{eq:tail}. In its bracket, $k^3$ comes from the forcing of a deep liquid by a normal pressure and from the Doppler spacing, and the product $\omega c_g=\tfrac12\dd\omega^2/\dd k$ comes from the dispersion relation, whatever its form. With $\wt^2=(\kt+\kt^3)/2$, the bracket of Eq.~\eqref{eq:tail} is proportional to $\kt^3\mathcal F/(1+3\kt^2)$, which gives the Gaussian threshold quoted in the text; in the capillary ($\kt_0\gg1$) and gravity ($\kt_0\ll1$) limits it reduces to $\kt \mathcal F$ and $\kt^3\mathcal F$. For capillary ripples, $\omega c_g=3\gamma k^2/2\rho$ and $c_g=3\omega/2k$, so that Eq.~\eqref{eq:tail} reads $\mR\simeq(p^2Vk_0/9\gamma\Omega)\,\dd(k\mathcal F)/\dd k=(2^{1/3}/9)(p^2/\gamma)\,\Vt\,\Ot^{-1/3}\,\dd(\kt \mathcal F)/\dd\kt$ at $\kt_0=(2\Ot^2)^{1/3}$.

In the capillary limit, the mean force has the closed form~\eqref{eq:EMtwo} at any speed. Without gravity, the problem depends on the single parameter $\lambda=\rho V^3/(\gamma\Omega)=(V/c_\Omega)^3=2\Vt^3/\Ot$, with $c_\Omega$ the phase speed of the capillary ripple of frequency $\Omega$. With $u=kV/\Omega$, the roots of $P_{1,2}$ solve $u^3=\lambda(u\pm1)^2$, and the kinematic weight $\kt_n^2/|P_j'|$ reduces to $A=|u\pm1|/|u\pm3|$. For $\lambda<27/4$, above the capillary resonance line $\Ot=8\Vt^3/27$, only $u_u$ (root of $P_1$) and $u_*$ radiate, which gives Eq.~\eqref{eq:EMtwo} for any $\mathcal F$. As $\lambda\to0$, $u_{u,*}=\lambda^{1/3}\big(1\pm\tfrac23\lambda^{1/3}\big)+O(\lambda)$ and the weights are $\tfrac13\pm\tfrac29\lambda^{1/3}$; to first order in $\lambda^{1/3}=\tfrac32V/c_g$, Eq.~\eqref{eq:EMtwo} reduces to the capillary form of Eq.~\eqref{eq:tail}.

Since Eq.~\eqref{eq:Rw} is odd in $V$, the terms neglected in Eq.~\eqref{eq:tail} are of relative order $(V/c_g)^2$, or $[(V/c_g)\,\dd\ln \mathcal F/\dd\ln k]^2$ if this is larger. At this order the threshold of a Gaussian is lowered by a fraction $\kappa(V/c_g)^2$, where the coefficient $\kappa$ equals $1$ in the capillary limit, where Eq.~\eqref{eq:EMtwo} gives $\Ot_c\big(1-\tfrac49\lambda^{2/3}\big)$, and $\tfrac12$ in the gravity limit (Supplemental Material). In between, $\kappa=0.73$ for $k_cb=0.369$ (numerical), whose exact threshold at $\Vt=0.5$ lies $8\%$ below criterion~\eqref{eq:criterion}. High frequency keeps $V/c_g$ small even at finite speed: at $\Vt=0.5$, $k_cb=0.05$ and $\Ot=60$, where $V/c_g=0.11$, Eq.~\eqref{eq:tail} gives $\mR=-6.06\times10^{-3}\,p^2/\gamma$, against $-6.09\times10^{-3}\,p^2/\gamma$ from the exact roots.

\onecolumngrid
\section*{Supplemental Material}

Equations of the Letter are referred to as Eq.~(L$n$), those of this Supplemental Material as Eq.~(S$n$). Notation is that of the Letter: scaled quantities carry a tilde (wavenumbers in units of $k_c$, speeds of $c_{\min}$, frequencies of $\omega_c$), $\wt^2=(\kt+\kt^3)/2$, $\tilde R=\mR/(p^2/\gamma)$, and the Gaussian profile $p_e\propto e^{-x^2/2b^2}$ has $\mathcal F=e^{-(\kt k_cb)^2}$. ``Exact'' values are sums over the roots, Eq.~(L3): the roots of the cubic polynomials $P_1$ and $P_2$ are the eigenvalues of their companion matrices, the weights are evaluated in logarithmic form to avoid underflow, and thresholds are located by bisection in $\Ot$ at fixed $\Vt$. Each statement is marked as derived, numerical (computed but not proved), fitted, or interpretation. The parts follow the order in which the Letter refers to them:
A, thrust at any point, and non-monotonic spectra;
B, wide sources;
C, the lowest thrust frequency of narrow sources;
D, the initial-value problem and the simulations of Fig.~3;
E, viscosity;
F, the thrust of the example of the Letter versus frequency, a steady component of the pressure, such as radiation pressure, and a vibrating blade.

\paragraph*{Map of the regimes.} Most asymptotic results rest on the two-wave regime of the End Matter, in which only the forward root $k_u$ of $P_1$ and the retrograde root $k_*$ radiate, as at every $V$ below $0.77\,c_{\min}$, the minimum group velocity, and at any speed above all the resonance lines of Fig.~2 of the Letter. When, in addition, $V\ll c_g$, the sign of $\mR$ follows from Eqs.~(L6) and~(L7). Since $c_g$ is large at low and at high frequency, this covers small speeds and also both ends of the frequency range. The table locates each result.
\begin{center}
\begin{tabular}{>{\raggedright}p{0.18\textwidth}>{\raggedright}p{0.25\textwidth}>{\raggedright}p{0.38\textwidth}>{\raggedright\arraybackslash}p{0.12\textwidth}}
  regime & condition & result & where\\ \hline
  two-wave, first order & only $k_u$, $k_*$ radiate (e.g.\ $V<0.77\,c_{\min}$); $V\ll c_g$ & Eqs.~(L6), (L7) & Letter, End Matter\\
  \quad capillary limit & $\kt_0\gg1$ & $\alpha=1$; threshold of narrow sources, $\Ot_c\propto(k_cb)^{-3/2}$ & Letter, End Matter\\
  \quad gravity limit & $\kt_0\ll1$ & $\alpha=3$; drag of the line of zero width; floor of wide sources, $\Ot_f\propto(k_cb)^{-1/2}$ & Letter, End Matter, B\\
  two-wave, second order & only $k_u$, $k_*$ radiate; next order in $V/c_g$ & threshold of a Gaussian multiplied by $1-\kappa(V/c_g)^2$: $\kappa=1$ (capillary), $\tfrac12$ (gravity), $0.73$ at $k_cb=0.369$ & End Matter, B\\
  capillary model, any speed & no gravity; above the capillary resonance line, $\lambda<27/4$ & two-wave formula (L8) & Letter, End Matter, C\\
  near the resonance lines & roots merge & lowest thrust frequency, about three times below that of (L7): narrow sources (line of $P_2$), wide sources (branch of $P_1$, well above $c_{\min}$) & Letter, C, B\\
  wide source at a fixed point & $b\to\infty$; spectrum decaying faster than any power of $k$ & thrust at any point off the resonance lines & Letter, A
\end{tabular}
\end{center}

\section{A. Thrust at any point, and non-monotonic spectra}

\paragraph*{Thrust is possible at any point.} At a given point $(\Vt,\Ot)$, with $\Vt>0$ and $\Ot\neq0$, off the resonance lines where the kinematic weights diverge, the retrograde root $k_*$ is the smallest radiated wavenumber, and the others lie at a finite distance from it: the forward roots of $P_2$ satisfy $kV>\Omega>k_*V$, and the roots of $P_1$ satisfy $\omega(k)=kV+\Omega>\Omega>\omega(k_*)$ (End Matter). For a Gaussian profile, $\mathcal F(k_n)/\mathcal F(k_*)=e^{-(k_n^2-k_*^2)b^2}$ then vanishes for every forward root as $b\to\infty$, while the kinematic weights do not depend on $b$. Only the retrograde term survives in Eq.~(L3), and a wide enough Gaussian is pushed (derived). The argument holds for any profile of fixed shape widened by a factor $b$, $\mathcal F(k)=W(kb)$, provided that $W$ decays faster than any power of $k$ and does not vanish, as for the Lorentzian profile, $W=e^{-2kb}$: the ratio $W(k_nb)/W(k_*b)$ then vanishes as $b\to\infty$. If $W$ decays as a power, $W\propto(kb)^{-m}$ as for the exponential profile ($m=4$), this ratio tends to $(k_*/k_n)^m$, and widening the source does not suffice. The required width diverges as $V\to0$, where the roots merge, and near the resonance lines. For instance, at $(\Vt,\Ot)=(1.5,0.3)$, the point of Fig.~1 of the Letter, where $\kt_*=0.073$ and the next root is $\kt=0.66$, $\tilde R=+0.038$ for $k_cb=1$ and $-5.3\times10^{-4}$ for $k_cb=5$; at $(2,0.05)$, where the two smallest roots are $\kt_*=0.0036$ and $\kt=0.0095$, the sign changes only between $k_cb=100$ and $200$ (numerical). This is consistent with the floor of part B, $\Ot_f\propto(k_cb)^{-1/2}$, which tends to zero for wide sources. The same profile is dragged at other points: positivity can hold only within classes of profiles, and no condition on $\mathcal F$ alone decides the sign at every point.

\paragraph*{Non-monotonic spectra.} In the two-wave regime, criterion~(L7) is local and applies to any smooth $\mathcal F$, monotonic or not. For a uniform pressure over $|x|<b$, $\mathcal F=[\sin(kb)/(kb)]^2$ vanishes at $kb=m\pi$; just below each zero, $-\dd\ln \mathcal F/\dd\ln k$ is large and the source is pushed, while just above it, the same quantity is large and negative, and the source is dragged. The sign then alternates with $\Omega$: for $k_cb=0.5$ at $\Vt=0.05$, the exact roots give thrust for $2.9<\Ot<11.3$, drag for $11.3<\Ot<19.9$, thrust again for $19.9<\Ot<31.6$, and so on, the zeros of $\mathcal F$ falling at $\Ot=11.3$ and $31.6$ (numerical).

\section{B. Wide sources}

\paragraph*{The floor.} For $k_cb\gg1$, thrust appears at low frequency, where the two competing waves, $k_u$ (forward, of $P_1$) and $k_*$, are long gravity waves, $\kt_u\simeq\kt_*\simeq2\Ot^2$. Here $V/c_g=4\Vt\Ot\to0$ at any fixed $\Vt$, so that the first-order rule (L6) holds at any speed at which only these two waves radiate, in particular for $V<0.77\,c_{\min}$, the minimum group velocity. It reads
\begin{equation}
  \tilde R\simeq2\Vt\Ot\,\frac{\dd}{\dd\kt}\big[\kt^3\mathcal F(\kt)\big]_{\kt=2\Ot^2}=8\Vt\Ot^5\,\mathcal F\,(3+s),\qquad s=\frac{\dd\ln \mathcal F}{\dd\ln\kt}\bigg|_{\kt=2\Ot^2},
  \label{eq:floor}
\end{equation}
which gives the drag $24\Vt\Ot^5$ of the line of zero width, $s=0$. Thrust requires $s<-3$. For the Gaussian, with $q=2\Ot^2k_cb$, $\tilde R\simeq8\Vt\Ot^5(3-2q^2)e^{-q^2}$, and the source is dragged at all frequencies below
\begin{equation}
  \Ot_f=\Big(\frac38\Big)^{1/4}(k_cb)^{-1/2}=0.783\,(k_cb)^{-1/2},
\end{equation}
which we call the floor, and pushed just above it, independently of $V$ at this order (derived). At the next order in $V/c_g$, the threshold is $\Ot_f\big(1-8\Vt^2\Ot_f^2\big)=\Ot_f\big[1-\tfrac12(V/c_g)^2\big]$, that is, $\kappa=\tfrac12$ in the notation of the End Matter, or $\Ot_f\sqrt{k_cb}\simeq0.7825-3.83\,\Vt^2/k_cb$ (derived). The exact lower edge of the thrust region gives $\Ot\sqrt{k_cb}=0.776$, $0.779$ and $0.782$ for $k_cb=50$, $100$ and $1000$ at $\Vt=0.3$, against $0.776$, $0.779$ and $0.782$ from this expression.

\paragraph*{Strongest thrust.} At fixed width, $\Ot^5(3-2q^2)e^{-q^2}\propto q^{5/2}(3-2q^2)e^{-q^2}$ is most negative for
\begin{equation}
  q_*^2=\frac{15+\sqrt{105}}{8}=3.156,\qquad \Ot_*=0.9425\,(k_cb)^{-1/2}=1.204\,\Ot_f,\qquad \tilde R_*=-0.8393\,\Vt\,(k_cb)^{-5/2}
\end{equation}
(derived at the order of Eq.~\eqref{eq:floor}). For $k_cb=70.7$ and $\Vt=0.3$, the exact minimum is $\Ot_*=0.1112$ (predicted $0.1121$) and $\tilde R_*=-5.77\times10^{-6}$ (predicted $-5.99\times10^{-6}$); the relative deviations, $0.8\%$ and $3.6\%$, decrease as $\Vt^2/k_cb$ (numerical). The thrust of wide sources is thus weak, decreasing as $(k_cb)^{-5/2}$.

\paragraph*{Other profiles.} Equation~\eqref{eq:floor} holds for any $\mathcal F$: at low frequency, wherever only $k_u$ and $k_*$ radiate, the source is dragged while $\kt^3\mathcal F$ increases at $\kt=2\Ot^2$; it is pushed just above $\Ot_f=(\kt_m/2)^{1/2}$, where $\kt_m$ is the first maximum of $\kt^3\mathcal F$. For a profile of fixed shape, $\kt_m\propto(k_cb)^{-1}$, so that $\Ot_f\propto(k_cb)^{-1/2}$; only the prefactor depends on the shape, and on how $b$ is defined for it. The exact roots confirm the prefactor for three shapes, at $k_cb=10^4$ and $\Vt=0.3$ and $0.7$:
\begin{center}
\begin{tabular}{lllcc}
  profile & $p_e(x)$ & $\mathcal F(\kt)$ & $\Ot_f\sqrt{k_cb}$ predicted & exact\\ \hline
  Gaussian & $e^{-x^2/2b^2}$ & $e^{-(\kt k_cb)^2}$ & $(3/8)^{1/4}=0.7825$ & $0.7825$, $0.7824$\\
  Lorentzian & $(1+x^2/b^2)^{-1}$ & $e^{-2\kt k_cb}$ & $(3/4)^{1/2}=0.8660$ & $0.8660$, $0.8658$\\
  exponential & $e^{-|x|/b}$ & $[1+(\kt k_cb)^2]^{-2}$ & $(3/4)^{1/4}=0.9306$ & $0.9306$, $0.9305$
\end{tabular}
\end{center}
If $\mathcal F$ nowhere decays faster than $\kt^{-3}$, there is no floor, and the source is dragged at all low frequencies, like the line of zero width.

\paragraph*{Above $c_{\min}$.} Further waves radiate, all forward. Where they are short, a wide Gaussian filters them and the floor persists: the exact lower edge is $\Ot\sqrt{k_cb}=0.782$, $0.782$ and $0.781$ at $\Vt=1.2$, $1.5$ and $2$ for $k_cb=10^4$ (numerical). The floor requires the long forward wave $k_u$. This wave is born, with a second root of $P_1$, on the low-frequency branch of the resonance line of $P_1$, $\Ot\simeq1/(8\Vt)$; this branch is the classical critical frequency $\Omega=g/4V$ of gravity waves (see, e.g., Ref.~\cite{Coene1985}). The floor therefore holds as long as $\Ot_f$ lies below this branch, that is, for $\Vt\lesssim0.16\,(k_cb)^{1/2}$. At larger speeds, $P_1$ has a single, short root above the branch; no long forward wave remains to drag the source, and thrust extends below $\Ot_f$, down toward the branch. Just below the branch, the two new waves of $P_1$ are born as a double root, with a kinematic weight that diverges (integrably, in the inviscid linear theory), so that $\mR\to+\infty$ there for any profile whose spectrum does not vanish at the double root; a band of drag always borders the branch from below (derived). Minimized over $V$, the thrust frequency of a very wide Gaussian is therefore lowest well above $c_{\min}$. In the limit $k_cb\to\infty$ at fixed $\Vt/\sqrt{k_cb}$ and $\Ot\sqrt{k_cb}$, the boundary $\mR=0$ meets the branch at
\begin{equation}
  \Vt\simeq0.5237\,(k_cb)^{1/2},\qquad \Ot\simeq0.2387\,(k_cb)^{-1/2},
\end{equation}
with $0.5237=[3\sqrt2/(64\ln(1+\sqrt2))]^{1/4}$ and $0.2387=1/(8\times0.5237)$, a factor $0.7825/0.2387=3.28$ below the floor (derived). That this point is the lowest of the thrust region is a numerical finding: the exact minima over the plane are $\Ot=0.0741$, $0.0531$, $0.0337$ and $0.0239$ for $k_cb=10$, $20$, $50$ and $100$, against $0.0755$, $0.0534$, $0.0338$ and $0.0239$. As in part C, this minimum lies at the edge of a resonance, where viscosity may shift it; this has not been studied. The floor $\Ot_f$ quoted in the Letter is thus the threshold of wide sources at all $V<0.77\,c_{\min}$ and, above, up to $\Vt\simeq0.16\,(k_cb)^{1/2}$.

\section{C. Lowest thrust frequency of narrow sources}

At small speed the threshold is horizontal in the $(\Vt,\Ot)$ plane (Fig.~2 of the Letter). At larger speed it dips toward the resonance line of $P_2$, because there the two competing waves are far apart in wavenumber: in the capillary limit, at the line ($\lambda=27/4$, with $\lambda$ defined in the End Matter), $u_u=8.4435$ and $u_*=3/4$, so that $k_u/k_*=11.3$, and a modest filtering suffices to outweigh the forward wave. In the capillary two-wave formula~(L8), the threshold frequency of a Gaussian decreases monotonically as $\lambda\to27/4^-$ (numerical), so that the lowest thrust frequency of a narrow source, minimized over $V$, lies at the edge of the line. That this edge is the global minimum also in the full model is a numerical finding. At the edge, the weights in Eq.~(L8) are $A_*=1/9$ and $A_u=(u_u+1)/(u_u+3)=0.8252$, and the threshold condition reads
\begin{equation}
  9A_u\,\mathcal F(k_u)=\mathcal F(k_*),\qquad \kt_{u,*}=\tfrac23u_{u,*}\Ot^{2/3},
\end{equation}
where $u_u$ is the real root of $4u^3-27u^2-54u-27=0$,
\begin{equation}
  u_u=\frac94+\frac34\Big[(71+8\sqrt2)^{1/3}+(71-8\sqrt2)^{1/3}\Big].
\end{equation}
For a Gaussian this gives (derived)
\begin{equation}
  \Ot_{\min}\simeq a\,(k_cb)^{-3/2},\qquad a=\left[\frac{9\ln(9A_u)}{4(u_u^2-u_*^2)}\right]^{3/4}=0.1269,
\end{equation}
reached at $\Vt\simeq(27\Ot_{\min}/8)^{1/3}$. The ratio to the threshold $\Ot_c$ given by criterion~(L7), $\Ot_c/\Ot_{\min}=2^{-5/4}/a=3.3$, depends only on the shape of the profile. In the full model, the boundary meets the resonance line of $P_2$ at $\Ot=127.0$ for $k_cb=0.01$, against $126.9$ predicted; for $k_cb=0.1$ the lowest thrust point is $\Ot=4.33$ at $\Vt=2.47$, a factor $3.1$ below $\Ot_c$ (numerical). This minimum lies at the edge of a resonance, where the inviscid linear theory has integrable peaks; viscosity, which smooths them, may shift it, and this has not been studied. The threshold given by criterion~(L7) lies far from any resonance.

\section{D. Initial-value problem and simulations}

The End Matter shows, after Eq.~(L12), that the start from rest selects the radiation condition for each root, the retrograde one included; that the two prescriptions agree is classical for steady sources~\cite{Lighthill1978}. We add three points.

\paragraph*{Fate of the free waves.} In the frame of the source, the free waves of Eq.~(L12) have the frequencies $\omega-kV$ and $-(\omega+kV)$, which do not depend on $\Omega$. Away from the roots of $D_j$, each contributes to $\zeta(x',t)$ an integral $\int\mathcal A(k)\,e^{i[kx'+\theta(k)t]}\dd k$ with a smooth amplitude. At fixed $x'$, its phase is stationary only where $\theta'(k)=0$, that is, where the group velocity equals $V$. When $V$ is below the minimum group velocity, $0.768\,c_{\min}$, the integral vanishes as $t\to\infty$ (Riemann--Lebesgue lemma), algebraically since the amplitude is not smooth at $k=0$, where $\omega\propto k^{1/2}$; otherwise it decays as $t^{-1/2}$, the packet emitted at that group velocity staying with the source. In the language of Ref.~\cite{Kolomeisky2023}, a source slower than the minimum group velocity stays in the quiet zone of the splash emitted at switch-on. The transient thus leaves the neighborhood of the source by dispersion, not by dissipation, which requires an unbounded domain.

\paragraph*{Switch-on.} The argument does not depend on how the pressure is switched on, provided it is switched on within a finite time: a smooth switch-on only changes the smooth amplitudes of the free waves.

\paragraph*{Advanced condition.} The advanced condition, $\varepsilon\to0^-$, changes the sign of every resonant part, and therefore of $\mR$, which comes only from them (End Matter, Eqs.~(L10)--(L11)). At $\Vt=0.5$, $\Ot=1.04$ and $k_cb=1$, for instance, the radiation condition gives $\tilde R=-0.0142$ and the advanced condition $+0.0142$.

\paragraph*{Numerical details of the simulations of Fig.~3 of the Letter.} Units $\rho=\gamma=g=1$, so that $k_c=1$ and $c_{\min}=\omega_c=\sqrt2$. Wavenumbers $k>0$ lie on a grid of spacing $2\pi/L$ with $L=6000\,k_c^{-1}$, up to $\kt=8$ (7639 modes); $k=0$ carries no force. The truncation is harmless: at the frequencies used, all radiated roots lie below $\kt=3.1$, and the modes that do not radiate contribute no mean force. Each mode obeys $\partial_{tt}\hat\zeta+\omega^2\hat\zeta=-k\,\hat P$, with $\hat P=e^{ikVt}\cos(\Omega t)\,a(t)$, that is, $\hat p_e=1$, from rest. It is integrated by the fourth-order Runge--Kutta scheme, with an integer number of steps per period and $\omega_c\delta t\le0.04$. The switch-on is $a(t)=\sin^2[\pi t/(8T)]$ over the first four periods $T=2\pi/\Omega$, then $a=1$. The force is $R(t)=-(1/\pi)\,\mathrm{Re}\sum_k\Delta k\,\mathcal F(k)\,\hat P^*\,ik\,\hat\zeta$, the sum over $k>0$ folding in the contribution of $k<0$. Since the modes are uncoupled and $\hat\zeta\propto\hat p_e$, the same run gives $R(t)$ for every profile through the factor $\mathcal F(k)$. The mean is taken over periods $25$ to $36$, with the same number of samples in each period. Runs were made at $\Vt=0.5$ for $\Ot=0.25$, $0.5$, $0.7$, $1.04$, $1.3$, $1.8$, $2.2$ and $2.5$, and evaluated for the line of zero width and for Gaussians of width $k_cb=0.5$ and $1$. The 24 values differ from the root sum (L3) by less than $6\times10^{-6}\,p^2/\gamma$ (numerical). This difference is the error of the time integration: at $\Ot=0.25$ and $1.04$, halving the time step divides it by 16 to 31, consistent with a fourth-order scheme, while halving $L$ changes the results by less than $10^{-9}\,p^2/\gamma$. Since $V=0.5\,c_{\min}$ is below the minimum group velocity, no start-up packet stays with the source.

\section{E. Viscosity}

A free wave of wavenumber $k$ has its amplitude damped at the rate $2\nu k^2$. We model viscosity by taking $\varepsilon(k)=2\nu k^2$ in Eq.~(L9), and evaluate the mean force from Eq.~(L10), which holds unchanged for a damping that depends on $k$. This reproduces the damping of free waves to first order in $\nu$; whether it is also exact to first order for the forced response is not established, since the viscous normal stress could modify the coupling to the pressure at the same order. The full viscous problem has been treated for the wave resistance of a steady source~\cite{RichardRaphael1999}. For water, $\tilde\nu=\nu k_c/c_{\min}=1.6\times10^{-3}$, and the threshold of a Gaussian at $\Vt=0.5$ is lowered (numerical):
\begin{center}
\begin{tabular}{lccccc}
  $k_cb$ & $1$ & $0.369$ & $0.3$ & $0.05$ & $0.01$\\ \hline
  $\Ot$ at threshold, inviscid & $0.7587$ & $2.121$ & $2.754$ & $37.21$ & $419.2$\\
  $\Ot$ at threshold, viscous & $0.7568$ & $2.104$ & $2.727$ & $36.16$ & $393.4$\\
  relative shift & $-0.25\%$ & $-0.82\%$ & $-0.97\%$ & $-2.8\%$ & $-6.2\%$\\
  $2\nu k_0^2/\Omega$ & $0.23\%$ & $0.56\%$ & $0.64\%$ & $1.7\%$ & $3.8\%$
\end{tabular}
\end{center}
Here $k_0$ is the root of $\omega(k_0)=\Omega$ at the inviscid threshold. The column $k_cb=0.369$ is the source of the Letter ($b=1$~mm). For narrow sources the shift follows $\Delta\Omega/\Omega\simeq-3.9\,\tilde\nu\,(k_cb)^{-1/2}$ (fitted to the table: $-2.8\%$ and $-6.2\%$ against $-2.8\%$ and $-6.2\%$), the same scaling as $2\nu k_0^2/\Omega$.

The lowering is plausibly general. Damping that grows as $k^2$ attenuates the short forward waves more than the long retrograde one, and so acts as an additional filter (interpretation). We have not proved it. At finite $\varepsilon$, moreover, the whole Lorentzian of each mode contributes to Eq.~(L10), not only the roots, so that the correction is not a property of the radiated waves alone. A damping independent of $k$ can have the opposite effect. At $k_cb=1$ and $\Vt=0.5$, take a constant damping equal to $2\nu k_0^2$, with $\tilde\nu=0.03$, some twenty times the viscosity of water, chosen to make the effect visible: it raises the threshold from $0.759$ to $0.778$, whereas $2\nu k^2$ lowers it to $0.727$ (numerical). The model fails for very viscous liquids, in which capillary waves are nearly overdamped.

\section{F. The example of the Letter, a steady component of the pressure, and a vibrating blade}

\paragraph*{Thrust versus frequency.} For the Gaussian source of the Letter ($b=1$~mm on water, $k_cb=0.369$) at $V=0.5\,c_{\min}$, the exact roots give (numerical):
\begin{center}
\begin{tabular}{lcccccccc}
  $\Ot$ & $2.5$ & $3$ & $3.5$ & $4$ & $4.5$ & $5$ & $6$ & $8$\\
  frequency (Hz) & $34$ & $41$ & $47$ & $54$ & $61$ & $68$ & $81$ & $108$\\ \hline
  $\tilde R$ & $-0.0074$ & $-0.0133$ & $-0.0161$ & $-0.0170$ & $-0.0166$ & $-0.0156$ & $-0.0124$ & $-0.0064$
\end{tabular}
\end{center}
The thrust is largest at $\Ot\simeq4.07$ (55~Hz), where $\tilde R=-0.0170$; the example of the Letter, at $\Ot=4$, lies at this maximum to within $0.1\%$. At higher frequency the thrust decreases, because the Gaussian then filters the retrograde wave as well.

\paragraph*{Additivity.} Let the source carry a steady load in addition to the pulsation, $P(x,t)=p_s(x+Vt)+p_e(x+Vt)\cos(\Omega t)$. The response is the sum of a steady part, in the frame of the source, and of the pulsating response of the Letter. In $R=-\int P\,\partial_x\zeta\,\dd x$, the two cross terms oscillate at the frequency $\Omega$ in the frame of the source and vanish on average. For $\Omega\neq0$, therefore (derived),
\begin{equation}
  \mR=R_s[p_s]+\mR[p_e],
\end{equation}
where $R_s$ is the steady wave resistance of the load, which vanishes below $c_{\min}$~\cite{RaphaelDeGennes1996}. Below $c_{\min}$, the steady load does no work and feels no mean force, and the thrust of the pulsation is unchanged, whatever the load. Above $c_{\min}$, the load adds a drag proportional to its square. The cross terms add to $R(t)$ an oscillation at frequency $\Omega$, of amplitude proportional to the product of the two pressures.

\paragraph*{Radiation pressure.} Acoustic radiation pressure is positive, so that a beam whose intensity is modulated with the same profile carries a steady part $p_s(x)\ge|p_e(x)|$, with equality at full modulation. Below $c_{\min}$ this part leaves $\mR$ unchanged, but it deforms the surface, and the condition of linearity applies to the total pressure. For the Gaussian source of the Letter at $\Vt=0.5$, the steady response has a depth $0.47\,P_0/(\gamma k_c)$ and a maximal slope $0.30\,P_0/\gamma$, where $P_0=\int p_s\,\dd x$ (numerical). At full modulation, $P_0=p$, these exceed the pulsating response at the frequency of the Letter's example ($\Ot=4$: elevation $0.071\,p/(\gamma k_c)$, slope $0.16\,p/\gamma$), so that the steady part sets the limit of linearity: for $p/\gamma=0.3$, the value used in the Letter, the steady slope reaches $0.09$, and the total slope stays below $0.14$. If the amplitude, rather than the intensity, of the beam is modulated sinusoidally, the intensity also contains a harmonic at $2\Omega$. Its cross terms with the fundamental average to zero, but it radiates its own waves and adds its own mean force, again given by Eq.~(L3) with $\Omega$ replaced by $2\Omega$ and $p$ by the amplitude of the harmonic.

\paragraph*{Reading $\mR$ from the waves.} With no object to receive the force, $\mR$ follows from the far-field amplitudes $|\zeta_n|$ of the radiated waves. By the End Matter, wave $n$ contributes $r_n=\tfrac12\sigma_n\rho\,\omega(k_n)\,|c_{g,n}-\sigma_nV|\,|\zeta_n|^2$ (derived). For the example of the Letter ($b=1$~mm, $V=0.5\,c_{\min}$, $54$~Hz, $p/\gamma=0.3$), the forward wave ahead of the source has an amplitude of $27~\upmu$m and contributes $+0.011\,p^2/\gamma$, and the retrograde wave behind it has $56~\upmu$m and contributes $-0.028\,p^2/\gamma$ (numerical). The sign of $\mR$ thus survives an error of a factor $1.6$ on the ratio of the two amplitudes. With $\nu=10^{-6}$~m$^2$/s, viscosity reduces the amplitudes by a factor $e$ over $8$~cm ahead of the source and $31$~cm behind it; the amplitudes must therefore be measured, or extrapolated, close to the source. Free-surface synthetic Schlieren~\cite{Moisy2009}, which resolves surface elevations of order a micrometre, is suited to such measurements.

Throughout, the imposed pressure is assumed independent of the shape of the surface. Any dependence of $P$ on $\zeta$ or $\partial_x\zeta$ at first order, through the angle of incidence of the beam or a change of focusing, would add to $R$ a term quadratic in the amplitude, of the same order as $\mR$. It must be estimated for a given beam, and we have not done so.

\paragraph*{A vibrating blade.} A vertically vibrating blade, the line counterpart of the probe proposed in Ref.~\cite{DiamantRaphael2026}, would give the lateral force directly. Its meniscus, however, adds contact forces, and its wetted width varies during a cycle, so that the forcing is no longer of the form~(L1).


\begin{thebibliography}{99}

\bibitem{Havelock1918}
T. H. Havelock, Proc. R. Soc. London A \textbf{95}, 354 (1919).

\bibitem{RaphaelDeGennes1996}
E. Rapha\"el and P.-G. de Gennes, Phys. Rev. E \textbf{53}, 3448 (1996).

\bibitem{GinzburgFrank1947}
V. L. Ginzburg and I. M. Frank, Dokl. Akad. Nauk SSSR \textbf{56}, 583 (1947).

\bibitem{Ginzburg1996}
V. L. Ginzburg, Phys. Usp. \textbf{39}, 973 (1996).

\bibitem{GaponovGrekhov1983}
L. A. Ostrovskii, I. S. Dolina, and A. V. Gaponov-Grekhov, Dokl. Akad. Nauk SSSR \textbf{268}, 827 (1983).

\bibitem{Ostrovskii1986}
L. A. Ostrovskii, S. A. Rybak, and L. Sh. Tsimring, Sov. Phys. Usp. \textbf{29}, 1040 (1986).

\bibitem{Abramovich1986}
B. S. Abramovich, E. A. Mareev, and B. E. Nemtsov, Fluid Dyn. \textbf{21}, 147 (1986).

\bibitem{Metrikine1994}
A. V. Metrikine, Akust. Zh. \textbf{40}, 99 (1994) [Acoust. Phys. \textbf{40}, 85 (1994)].

\bibitem{HarrisBarotta2025}
D. M. Harris and J.-W. Barotta, Phys. Rev. Fluids \textbf{10}, 100503 (2025).

\bibitem{LonguetHiggins1977}
M. S. Longuet-Higgins, Proc. R. Soc. London A \textbf{352}, 463 (1977).

\bibitem{Rhee2022}
E. Rhee, R. Hunt, S. J. Thomson, and D. M. Harris, Bioinspir. Biomim. \textbf{17}, 055001 (2022).

\bibitem{Ho2023}
I. Ho, G. Pucci, A. U. Oza, and D. M. Harris, Phys. Rev. Fluids \textbf{8}, L112001 (2023).

\bibitem{Benham2022}
G. P. Benham, O. Devauchelle, S. W. Morris, and J. A. Neufeld, Phys. Rev. Fluids \textbf{7}, 074804 (2022).

\bibitem{Benham2024}
G. P. Benham, O. Devauchelle, and S. J. Thomson, J. Fluid Mech. \textbf{987}, A44 (2024).

\bibitem{ODonovan2026}
D. O'Donovan, M. D. Bustamante, O. Devauchelle, and G. P. Benham, J. Fluid Mech. \textbf{1029}, A4 (2026).

\bibitem{Boldin1991}
V. P. Boldin, A. I. Vesnitskii, and E. E. Lisenkova, Dokl. Akad. Nauk SSSR \textbf{318}, 849 (1991) [Sov. Phys. Dokl. \textbf{36}, 443 (1991)].

\bibitem{Lisenkova2007}
E. E. Lisenkova, Mech. Solids \textbf{42}, 860 (2007).

\bibitem{Doctors1978}
L. J. Doctors, J. Ship Res. \textbf{22}, 67 (1978).

\bibitem{HausslingVanEseltine1978}
H. J. Haussling and R. T. Van Eseltine, J. Ship Res. \textbf{22}, 170 (1978).

\bibitem{KhamisGammal2013}
E. G. Khamis and A. Gammal, Phys. Rev. A \textbf{87}, 045601 (2013).

\bibitem{RoccuzzoHerault2026}
M. Roccuzzo and J. H\'erault, Phys. Rev. Fluids \textbf{11}, 044805 (2026).

\bibitem{Couder2005}
Y. Couder, S. Proti\`ere, E. Fort, and A. Boudaoud, Nature \textbf{437}, 208 (2005).

\bibitem{Bush2015}
J. W. M. Bush, Annu. Rev. Fluid Mech. \textbf{47}, 269 (2015).

\bibitem{DiamantRaphael2026}
H. Diamant and E. Rapha\"el, J. Fluid Mech. \textbf{1045}, R1 (2026).

\bibitem{Lighthill1978}
J. Lighthill, \textit{Waves in Fluids} (Cambridge University Press, Cambridge, 1978).

\bibitem{Haskind1946}
M. D. Haskind, Prikl. Mat. Mekh. \textbf{10}, 33 (1946).

\bibitem{WehausenLaitone1960}
J. V. Wehausen and E. V. Laitone, in \textit{Handbuch der Physik}, Vol. 9, edited by S. Fl\"ugge (Springer, Berlin, 1960), p. 446.

\bibitem{GruePalm1985}
J. Grue and E. Palm, J. Fluid Mech. \textbf{151}, 257 (1985).

\bibitem{Vesnitskii1989}
A. I. Vesnitskii, N. D. Romanov, and G. A. Utkin, Dokl. Akad. Nauk SSSR \textbf{308}, 810 (1989).

\bibitem{SM}
See Supplemental Material at [URL will be inserted by publisher] for thrust at any point and non-monotonic spectra, wide sources, the lowest thrust frequency of narrow sources, the initial-value problem and the simulations, viscosity, the thrust of the example versus frequency, a steady component of the pressure, the force read from the waves, and a vibrating blade, which includes Refs.~\cite{RichardRaphael1999,Moisy2009}.

\bibitem{RichardRaphael1999}
D. Richard and E. Rapha\"el, Europhys. Lett. \textbf{48}, 49 (1999).

\bibitem{Moisy2009}
F. Moisy, M. Rabaud, and K. Salsac, Exp. Fluids \textbf{46}, 1021 (2009).

\bibitem{Kolomeisky2023}
E. B. Kolomeisky, Phys. Rev. E \textbf{107}, 024117 (2023).

\bibitem{Coene1985}
R. Coene, J. Fluid Mech. \textbf{153}, 103 (1985).

\end{thebibliography}
\end{document}